\documentclass{aa}  
\usepackage[colorlinks=true, urlcolor=blue, colorlinks=true, citecolor=blue, linkcolor=blue]{hyperref}
\usepackage{natbib}
\usepackage{graphicx}
\usepackage{txfonts}
\usepackage{lipsum}
\usepackage{subcaption}         
\usepackage{lscape}             
\usepackage{placeins}           

\usepackage[dvipsnames]{xcolor}
\usepackage{xspace}
\newcommand{\kms}{km~s$^{-1}$\xspace}

\newcommand{\oiii}{[\ion{O}{III}]$\lambda$5008\xspace}

\newcommand{\hb}{H$\beta$\xspace}

\begin{document}

\nolinenumbers
\makeatletter
\let\linenumbers\relax
\let\pagewiselinenumbers\relax
\let\runningpagewiselinenumbers\relax
\makeatother

   \title{The onset of stellar bars at Cosmic Noon}

   \subtitle{Photometric and kinematic properties of two mature barred galaxies at a redshift of $z\sim1.2$}




\author{J. A. L. Aguerri\inst{1,2}, V. Cuomo\inst{3}, L. Morelli\inst{4}, L. Costantin\inst{5}, M. Roshan\inst{6,7}, E. M. Corsini\inst{8,9}, \\ E. Borsato\inst{3}, C. Cabello\inst{10}, A. de Lorenzo-C\'aceres\inst{2,1}, F. D’Eugenio\inst{11,12}, D. Gasparri\inst{4,13}, A. Habibi\inst{6}, T. Kim\inst{14}, \\ Y. H. Lee\inst{15,16}, J. M\'endez-Abreu\inst{2,1}, N. Aparna\inst{4}, S. \'Ortiz-G\'omez\inst{3}, M. Perna\inst{5}, A. Pizzella\inst{8,9}, \and M. Santoro\inst{8}}
\institute{Instituto de Astrof\'{\i}sica de Canarias. C/ V\'{\i}a L\'actea s/n. 38205 La Laguna. Tenerife. Spain
   \and Departamento de Astrof\'{\i}sica de la Universidad de La Laguna. Av Astrof\'{\i}síco F. S\'anchez s/n. 38205, La Laguna. Tenerife. Spain
   \and Departamento de Astronom\'{\i}a, Universidad de La Serena, Av. Ra\'ul Bitr\'an 1305, La Serena, Chile
   \and Instituto de Astronom\'{\i}a y Ciencia Planetaria,
Universidad de Atacama, Avenida Copayapu 485, Copiap\'o, Chile
    \and Centro de Astrobiolog\'ia (CAB), CSIC-INTA, 
Ctra. de Ajalvir km 4, Torrej\'on de Ardoz, E-28850, Madrid, Spain
    \and Department of Physics, Faculty of Science, Ferdowsi University of Mashhad, P.O. Box 1436, Mashhad, Iran
    \and Research Center for Modeling and Computational Sciences, Faculty of Science, Ferdowsi University of Mashhad, Mashhad, Iran
    \and Dipartimento di Fisica e Astronomia “G. Galilei”, Università di Padova, vicolo dell’Osservatorio 3, I-35122 Padova, Italy
    \and INAF – Osservatorio Astronomico di Padova, Vicolo dell’Osservatorio 5, I-35122 Padova, Italy
    \and Departamento de Física y Matemáticas, Universidad de Alcalá, Campus Universitario, E-28871 Alcalá de Henares, Madrid, Spain
    \and Kavli Institute for Cosmology, University of Cambridge, Madingley Road, Cambridge CB3 0HA, UK
    \and Cavendish Laboratory -- Astrophysics Group, University of Cambridge, 19 JJ Thomson Avenue, Cambridge CB3 0HE, UK
    \and INAF - Osservatorio Astronomico di Roma, Via Frascati 33, 00078, Monte Porzio Catone, Italy
    \and Department of Astronomy, Yonsei University, 50 Yonsei-ro, Seodaemun-gu, Seoul 03722, Republic of Korea
    \and Department of Physics and Astronomy, Seoul National University, Gwanak-gu, Seoul 08826, Republic of Korea
    \and SNU Astronomy Research Center, Seoul National University, Gwanak-gu, Seoul 08826, Republic of Korea}

   \date{Received September 30, 20XX}

 
  \abstract
   {Bars are key drivers of the secular evolution of disc galaxies, shaping their structural and dynamical properties by redistributing angular momentum. Yet, the formation and evolution of bars across cosmic time, particularly at earlier epochs, remain poorly constrained.
}
   {We investigate the photometric and kinematic properties of EGS-12823 and EGS-24154, two massive barred galaxies at a redshift of $z\sim1.2$, using the {\em James Webb Space Telescope}, to assess whether galactic bars can already be dynamically evolved structures by Cosmic Noon.
} 
   {We analyse NIRCam broad-band imaging and NIRSpec integral-field spectroscopy to derive the structural parameters of the galaxies through photometric decomposition and characterise their stellar and ionized-gas kinematics through spectral fitting, thereby assessing the dynamical state of their discs and bars. 
}
   {Both galaxies host prominent stellar bars, with lengths of $R_{\rm bar}\sim6$ kpc, strengths of $S_{\rm bar}\sim0.5$, and bar-to-disc size ratios of $R_{\rm bar}/h\sim2.1$, comparable to those measured in massive barred galaxies in the local Universe. Their stellar and gas kinematics reveal an outer, rotation-dominated disc component ($v_{\rm g,rot}/\sigma_{\rm g}>1$) and an inner gas component characterized by high central velocity dispersions, consistent with the dynamically warm discs commonly observed at high redshift. The observed kinematic signatures further suggest the presence of bar-driven gas flows.
}
   {The large bar-to-disc size ratios and substantial bar strengths suggest that these bars are unlikely to be recently formed or transient features, but rather long-lived structures that have already undergone significant secular evolution. This supports a scenario in which bars form and grow predominantly at early cosmic times, with their subsequent evolution driven primarily by the continued growth of the host disc, resulting in a gradual decline in the bar-to-disc size ratio over cosmic time. The presence of well-developed bars in dynamically warm discs with large velocity dispersions could provides direct observational evidence that bar formation and long-term survival are not confined to dynamically cold discs.}   

   \keywords{Galaxies: evolution; Galaxies: formation; Galaxies: stellar content; Galaxies: structure}
   
   \titlerunning{Photometric and kinematic properties of two mature barred galaxies at $z\sim1.2$}
    
   \authorrunning{J. A. L. Aguerri et al.}

   \maketitle
\section{Introduction}
\label{sec:introduction}

Bars are the most common non-axisymmetric structures in disc galaxies and play a fundamental role in shaping their dynamical and secular evolution. Bars profoundly influence the internal evolution of galaxies, driving radial gas inflows, fueling central star formation, and promoting the buildup of classical bulges and pseudobulges \citep[see][for reviews]{Kormendy2004, Athanassoula2013, Sellwood2014}. Observations of the nearby Universe indicate that approximately $60\%$ of massive disc galaxies host bars, highlighting their role as long-lived dynamical structures \citep[e.g.,][]{Aguerri2009, Masters2011, Erwin2018}.

The structural and dynamical properties of bars provide valuable insights into the evolutionary history of disc galaxies. Numerical simulations have shown that bars can grow in both length and strength through the redistribution of angular momentum between the disc, bulge, and dark matter halo \citep{Debattista2000, Athanassoula2003}. The efficiency of this process depends on the dynamical state of the galaxy and can drive substantial bar growth over relatively short timescales at high redshift, where dynamical times are considerably shorter than in present-day galaxies \citep{vanderWel2014, Fragkoudi2025}. Observations of nearby galaxies have revealed scaling relations between bar size, disc structure, and stellar mass, further supporting the idea that bar evolution is closely coupled to the global evolution of their host discs \citep{Gadotti2011, Erwin2019, Cuomo2020, Cuomo2026}.

Understanding when and how bars form is therefore crucial for constraining the evolution of disc galaxies across cosmic time. Early studies based on \textit{Hubble Space Telescope} (HST) imaging showed that barred galaxies are already in place out to redshift $z\sim1$, albeit with a lower bar fraction than observed in the local Universe \citep{Jogee2004, Sheth2008, Sheth2012, Simmons2014}. These findings strengthened the view that bar formation is closely linked to the dynamical settling of galactic discs, which become progressively more stable and rotationally supported as the Universe evolves.
Despite this progress, the study of bars at high redshift remains challenging. The combined effects of limited spatial resolution, surface-brightness dimming, and intrinsically clumpy morphology of galaxies at early cosmic times have long hindered detailed structural and dynamical analyses. Consequently, most studies have focused primarily on identifying bars and measuring their fraction, whereas the structural properties and dynamical state of high-redshift bars remain poorly constrained.

The advent of the \textit{James Webb Space Telescope} (JWST) has revolutionized the study of barred galaxies at high redshifts. Its unprecedented spatial resolution and sensitivity enable the detection and detailed characterization of barred structures at epochs when disc galaxies are still assembling \citep{Costantin2023, Guo2023, Amvrosiadis2025, Boogaard2026, Cheng2026, LeConte2026a, Kalita2026, wise2026, Ivanov2026}. JWST observations have revealed a growing population of barred galaxies at $z \sim 1$--$4$, providing compelling evidence that dynamically settled discs capable of hosting bars were already in place at these early cosmic epochs \citep{Geron2025, Guo2025, LeConte2026a}. Together, these results suggest that bar formation can occur significantly earlier than previously thought and that bars and discs evolve in tandem, maintaining nearly constant relative size scaling relations over cosmic time \citep[e.g.,][]{Kim2021,Huertas-Company2025,LeConte2026a,Tsukui2026}.

In parallel, recent cosmological simulations have provided new insights into the formation and evolution of galactic bars in realistic environments. The Auriga simulations, a suite of high-resolution cosmological zoom-in simulations of Milky Way-like galaxies, predict that bars in massive disc galaxies can form at intermediate redshift, undergo rapid early growth, and attain relative sizes comparable to those observed in present-day galaxies \citep{Grand2017, Fragkoudi2025}. Large-volume cosmological simulations, including Illustris and IllustrisTNG, have further explored the statistical properties of barred galaxies across cosmic time, demonstrating that bar formation is strongly regulated by the dynamical state of galaxy discs, their gas content, merger history, and secular evolution \citep{Peschken2019, Zhao2020, RosasGuevara2022}. Meanwhile, high-resolution simulations of gas-rich, turbulent discs indicate that bars can develop even in dynamically warm systems, challenging the traditional picture that bar formation requires dynamically cold discs \citep{Kraljic2012, Ghosh2023, BlandHawthorn2024}. In these models, turbulence does not necessarily suppress bar formation; instead, it can coexist with, or even promote, the growth of large-scale non-axisymmetric instabilities.
Taken together, these numerical studies suggest that dynamically mature bars can already develop in galaxies that are still assembling their discs and retain significant levels of turbulence. However, direct observational constraints on the structural and kinematic properties of individual high-redshift bars remain limited.

This paper is the first in a series of three devoted to the structural and dynamical characterization of two prominent barred galaxies, EGS-12823 and EGS-24154, originally identified by \cite{Guo2023} in JWST imaging at a redshift of $z\sim1.2$. Here, we present a detailed photometric and spectroscopic analysis based on high-resolution NIRCam imaging and integral-field NIRSpec spectroscopy. We derive the structural properties of the bars and discs, investigate the stellar and ionized-gas kinematics, and assess the dynamical state of the bars.
In the second paper \citep[][hereafter Paper~II]{Costantin2026}, we investigate the stellar populations of EGS-24154, its bar-driven quenching, and the co-evolution of the bar and the active galactic nucleus (AGN). The third paper of the series (Cuomo et al., in prep., hereafter Paper~III) presents the measurement of the bar pattern speed in EGS-24154 and discusses its implications for the dynamical evolution of the system. Together, these three studies aim to situate these galaxies in the broader context of bar evolution across cosmic time and to assess whether dynamically evolved bars were already in place more than 8 Gyr ago.

This paper is organized as follows. Sect.~\ref{sec:data} introduces the target galaxies and the observational data. Sects.~\ref{sec:photometry} and \ref{sec:kinematics} describe the photometric and kinematic analyses, respectively. Finally, Sect.~\ref{sec:discussion} discusses the results, while Sect.~\ref{sec:conclusions} summarizes the main conclusions.
Throughout this work, we assume vacuum spectral line wavelengths and a cosmology with $H_0 = 67.4$~km~s$^{-1}$~Mpc$^{-1}$,  $\Omega_{m} = 0.315$, and $\Omega_{\Lambda} = 0.685$ \citep{Planck2020}. 

\section{NIRSpec observations of the target galaxies}
\label{sec:data}

\subsection{Selection of the target galaxies}
\label{sec:sample}

Bars at $z>1$ remain challenging to detect and characterize. Their observed fraction declines with increasing redshift, although part of this trend is likely driven by observational biases rather than intrinsic evolution \citep[see][for a discussion]{Simmons2014}. While HST imaging has enabled systematic studies of barred galaxies out to $z\sim1.2$, it faces two major limitations. The first is related to wavelength coverage. Because bars are typically dominated by relatively old stellar populations, they are best traced at near-infrared (NIR) wavelengths, restricting the redshift range over which they can be robustly identified with HST \citep{Kim2021, Guo2023}. The second limitation is spatial resolution, which is crucial for accurately measuring bar structural properties. WFC3/F160W images have a spatial scale of $0.06\,\mathrm{arcsec\,pixel^{-1}}$ and a point-spread function (PSF) full width at half maximum (FWHM) of $\sim0.18$ arcsec. This corresponds to a physical resolution of $\sim1.4$ kpc at $z=1$. Consequently, a typical bar with length $R_{\rm bar}\sim5$ kpc is sampled by only $\sim3$ PSF resolution elements across its radius \citep[see][]{Liang2024}. Such limited resolution makes both the detection and characterization of bars more difficult at higher redshifts, particularly for small or intrinsically weak systems. 

These limitations are largely overcome by observations with the JWST, particularly those obtained with the NIRCam instrument \citep{Rieke2005, Rieke2023}. Although the PSF $\mathrm{FWHM}\sim0.16$ arcsec of the NIRCam/F444W images is comparable to that of the WFC3/F160W ones, the key advantage of JWST is its ability to probe substantially longer rest-frame wavelengths. At $z\sim1-3$, the NIRCam/F444W filter samples the rest-frame NIR emission of galaxies, providing a much cleaner view of the underlying old stellar population and stellar mass distribution. As a result, the effects of dust attenuation and the clumpy morphology associated with ongoing star formation are significantly reduced, enabling a more reliable identification and structural characterization of bars at high redshift.

Our target galaxies are drawn from \citet{Guo2023}, who identified six barred galaxies at redshifts $z>1$ using NIRCam/F444W imaging. We re-examined these systems to assess their suitability for measuring bar pattern speeds with the Tremaine \& Weinberg (TW) method \citep[][see also Paper III for details]{Tremaine1984}. We first selected galaxies with intermediate inclinations and no clear signs of strong interactions, thereby excluding EGS-23205 and EGS-26831. We then required the bar to have an intermediate position angle with respect to the disc major and minor axes, which ruled out EGS-30836. Finally, we projected the bar length onto the disc minor axis to determine whether at least three independent pseudo-slits could be placed across the bar, as required by the TW method. This criterion led to the exclusion of EGS-24268. 

The final sample therefore comprises two barred galaxies, EGS-12823 (RA=214.8829~deg, DEC=52.8361~deg; J2000.0) and EGS-24154 (RA=214.8743~deg, DEC=+52.8869~deg; J2000.0), located at redshifts $z=1.217$ and $z=1.174$, respectively. At these redshifts, the corresponding angular scales are $8.504$ and $8.548$ kpc arcsec$^{-1}$, respectively.
According to the analysis of \citet{Guo2023}, both galaxies host prominent bars with projected lengths of $R_{\rm bar}\sim 3.5$ kpc. They are massive and actively star-forming disc galaxies, with a stellar mass of $\log{(M_\star/{\rm M}_\odot)} \sim$ 10.63 and 11.04 for EGS-12823 and EGS-24154, respectivey, and a star formation rate of SFR$\sim 20$--$40$ M$_\odot$ yr$^{-1}$, offering the opportunity to investigate bar evolution during a key phase of galaxy assembly.


\subsection{Integral-field spectroscopic observations}
\label{sec:observations}

EGS-12823 and EGS-24154 were observed with the NIRSpec integral field unit (IFU) on February 27-28 and March 1, 2025, respectively, as part of the JWST GO3 program 5766  \citep[PIs: V.~Cuomo, M.~Roshan, and J.~A.~L.~Aguerri;][]{Cuomojwst2024}. The observations were carried out using the G140M grating and F070LP filter, providing a spectral resolution of $R \sim 1000$ over the wavelength range $0.90$--$1.27\,\mu$m and resulting in fully reduced three-dimensional data cubes. The data were obtained using the NRSIRS2 readout mode with 62 groups and an eight-point medium cycling dither pattern, yielding a total on-source exposure time of 36\,297~s.

The raw data are processed using a modified version of the JWST Science Calibration Pipeline \citep[version 1.15.0;][]{Bushouse2023} under the CRDS context \texttt{jwst\_1299.pmap}. The processing steps, described in detail by \citet{Perna2023} and \citet{DEugenio2024}, include corrections for frame-to-frame zero-level offsets, subtraction of vertical $1/f$ noise, and careful masking of bad pixels (e.g., at slice edges, in regions affected by leakage from failed open shutters, and residual ``snowball'' artifacts). In addition, we further reject strong outliers prior to the combination of all calibrated frames.  

The final data cube of each galaxy is reconstructed using the {\tt drizzle} algorithm with a spatial scale of  $0.09\,\mathrm{arcsec\,pixel^{-1}}$, consistent with the typical size of the PSF at these wavelengths \citep{DEugenio2024}. The resulting NIRSpec data cube is astrometrically registered to the Gaia DR3 reference frame \citep{gaiadr3}. Since the error extension of the calibrated cube is known to underestimate the actual errors, we follow the prescription detailed in \citet{Ubler2023} and rescale it to match the noise measured in regions with no contamination from any source.

We find that the calibrated data cube is affected by a prominent emission line at a rest-frame wavelength of $\lambda_{\rm rest}\sim4980$~\AA, which we identify as a metastable He line \citep[$\lambda_{\rm obs}=1.083~\mu$m; see][]{Brammer2014, Arribas2024}. We use this line to empirically characterize the instrumental spectral resolution across the data cube. Specifically, we extract the spectrum associated with each spaxel and fit the He line with a Gaussian profile. This procedure allows us to derive the instrumental resolution at each spatial position within the cube, which is subsequently used to correct the kinematic maps. We obtain a median instrumental resolution of $\sigma_{\rm inst}=170\pm16$~\kms.
Because the metastable He line is detected across the entire detector and falls between the \hb and \oiii emission lines, we remove its contribution from the calibrated cube. To this end, we construct a smoothed median spectrum from a $5\times5$~pixels background region and use it to correct the spectrum of each individual spaxel in the cube.

\section{Broad-band surface photometry}
\label{sec:photometry}

\begin{figure*}
    \centering
    \includegraphics[scale=0.30]{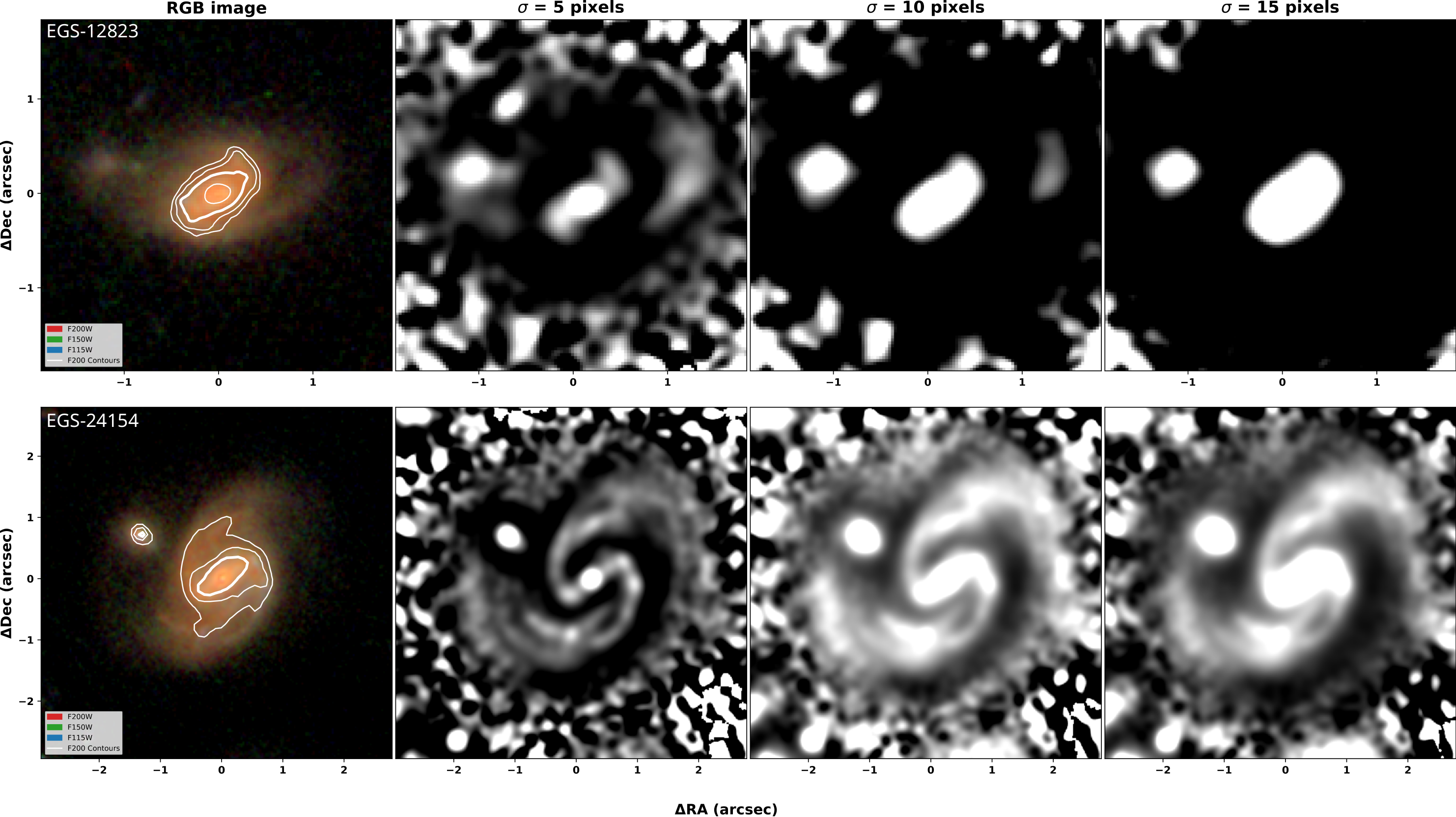}
    \hfill
    \caption{False-colour images (first column) and unsharp-masked images (second-to-fourth column) of EGS-12823 (top row) and EGS-24154 (bottom row). A set of isocontours is overlaid on the galaxy image to highlight its structure, with the thickest one delineating the bar region. The unsharp-masked images are obtained by smoothing the stacked images with circular Gaussian kernels of widths $\sigma=5$, 10, and 15 pixels. The field of view are oriented with North up and East left. }
    \label{fig:images}
\end{figure*}

We reanalyse the NIRCam imaging of the two galaxies presented in \citet{Guo2023} to infer the structural properties of their bars and discs. Figure~\ref{fig:images} (left panels) shows false-colour images of EGS-12823 and EGS-24154, constructed by combining the F115W, F200W, and F444W images, following \cite{2004PASP..116..133L}.
These bands are selected because they provide high-quality imaging while tracing the stellar structure of the galaxies over a broad wavelength range and minimising the impact of dust extinction and recent star formation. At $z=1.2$, the F115W and F200W filters probe the rest-frame V-band and z-band, respectively, which are dominated by intermediate-age stellar populations, whereas the F444W band traces the older stellar component and provides a cleaner view of the underlying mass distribution. Owing to its reduced sensitivity to dust and star-forming clumps, the F444W band is particularly well suited for analysing the bar structure.

\subsection{Disc properties}
\label{sec:discs}

In galaxies with prominent spiral structure, isophotal fitting can be significantly affected by non-axisymmetric features, making it difficult to reliably recover the underlying disc and bar parameters. To mitigate these effects, we construct unsharp-masked images of the galaxies to enhance their non-axisymmetric structures and facilitate the identification of spiral arms and other small-scale features. To improve the signal-to-noise ratio (S/N) and enhance the visibility of low surface-brightness structures, we build the stacked image of each galaxy  combining their F115W, F150W, and F200W data by matching their Point Spread Functions (PSF). 


\begin{figure*}[h!]
    \centering
    \includegraphics[scale=0.43]{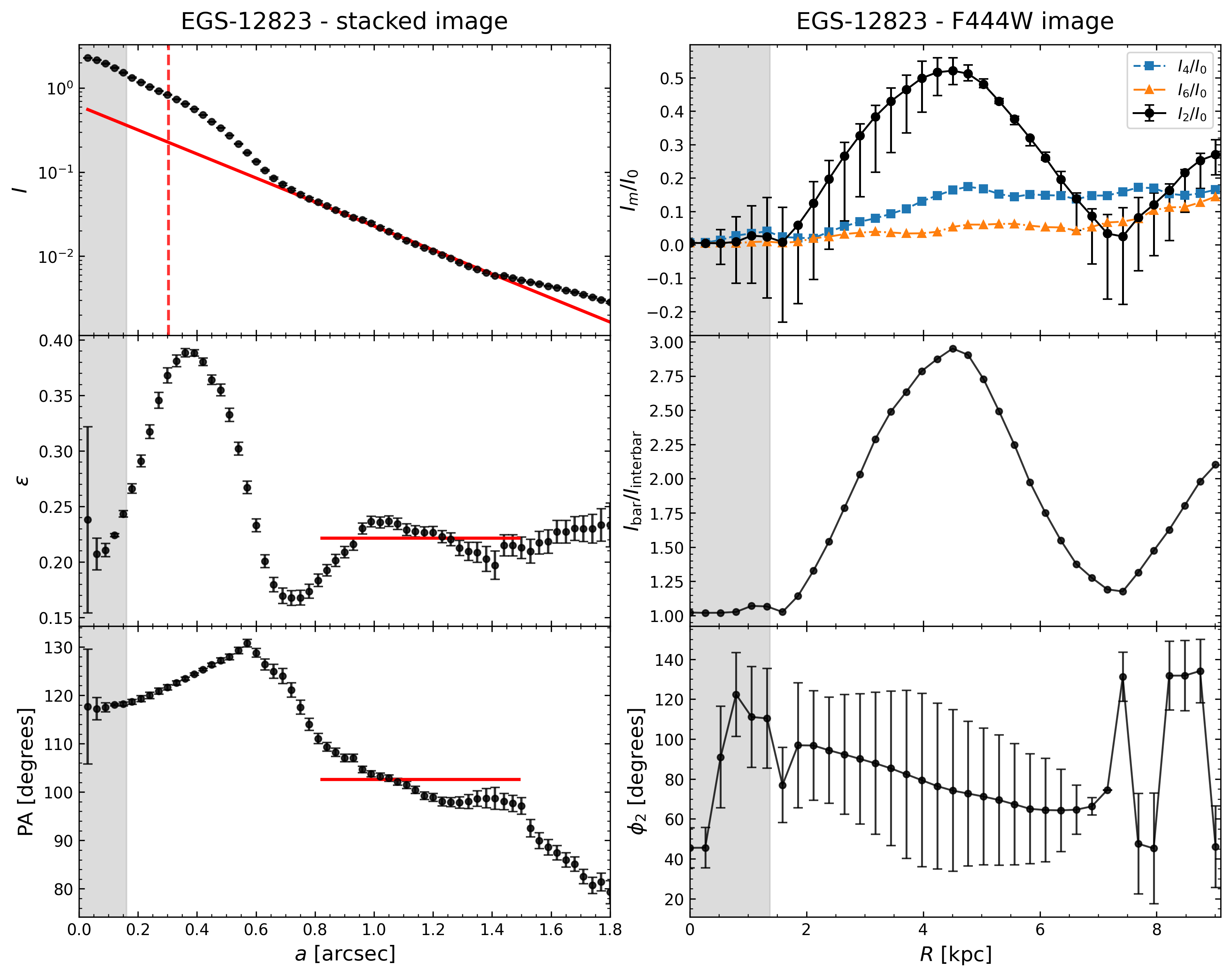}
    \includegraphics[scale=0.43]{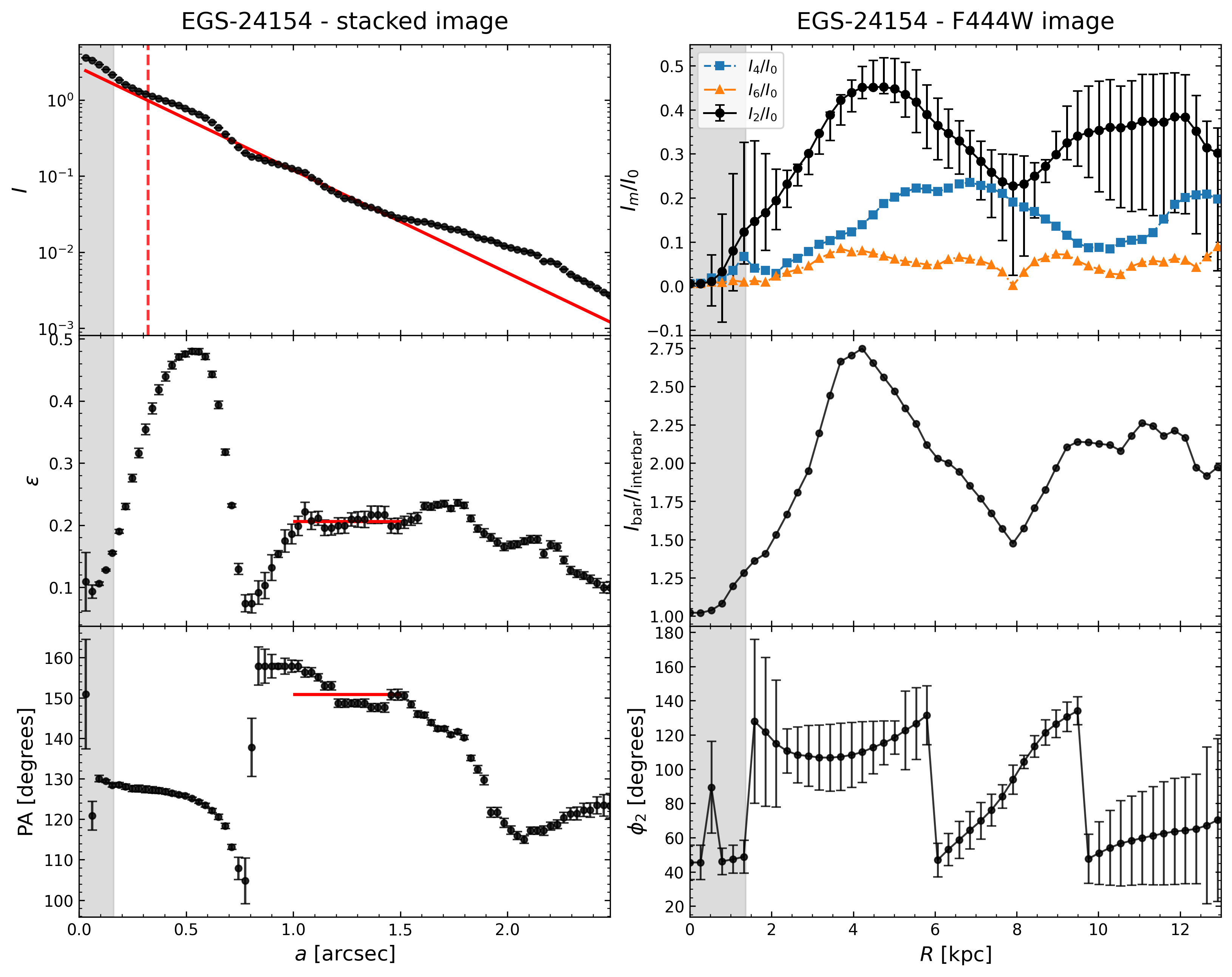}
    \caption{Photometric analysis of EGS-12823 (top panels) and EGS-24154 (bottom panels). For each galaxy, the left panels show the isophotal analysis of the stacked image. The radial profiles of the surface brightness (upper panel), ellipticity (central panel), and position angle (lower panel) are shown as a function of the semi-major axis of the best-fitting isophotal ellipses. The red lines show the best-fitting exponential function to the disc surface-brightness distribution and estimated values of the position angle and ellipticity. The vertical dotted lines mark the recovered disc scale length. The right panels show the Fourier analysis of the F444W image. The radial profiles of the relative amplitude of the $m = 2$ (black points), $m = 4$ (blue squares), and $m = 6$ (orange triangles) Fourier components (top panel), bar-to-interbar intensity ratio (central panel), and phase angle of the $m=2$ mode (bottom panel) are shown as a function of galactocentric distance. The grey region marks the extension of the PSF of the F444W images.}
    \label{fig:ellipse}
\end{figure*}


Following the procedure described by \citet{morelli2004}, we divide each stacked image by a smoothed version of itself, obtained by convolving the image with a circular Gaussian kernel with widths of $\sigma=5$, 10, and 15 pixels (Fig.~\ref{fig:images}, right panels). This technique enhances surface-brightness fluctuations and highlights structures on spatial scales comparable to the adopted smoothing kernel. The non-axisymmetric features of EGS-12823 and EGS-24154 become progressively smoother as the kernel width increases, while remaining clearly visible for the smallest kernel ($\sigma=5$ pixels). The unsharp-masked images also reveal distinct morphological differences between the two galaxies: EGS-12823 exhibits a prominent bar associated with no clear evidence of spiral structure, whereas EGS-24154 hosts a prominent bar and well-defined spiral arms. We use the unsharp-masked images to construct masks for the spiral arms, foreground sources, and nearby companions, which we apply during the isophotal fitting. This procedure enables us to derive the photometric properties of the discs and bars, while minimizing contamination from spiral structures.

We perform the isophotal analysis of the stacked images of the galaxies using the {\tt ellipse} algorithm in {\sc iraf} environment \citep{Jedrzejewski1987}. We fit the galaxy isophotes with ellipses fixing the centre coordinates after checking they do not vary within the uncertainties. The radial profiles of the azimuthally averaged surface brightness $\mu$, position angle PA, and ellipticity $\epsilon$ are shown in Fig.~\ref{fig:ellipse} (left panels) as a function of the semi-major axis of the ellipses.

The isophotal profiles exhibit the characteristic trends commonly observed in strongly barred galaxies in the nearby Universe \citep[see, e.g.,][]{Aguerri2000}. In particular, the ellipticity reaches a local maximum within the bar region, where the position angle remains approximately constant.
At larger projected radii, beyond ellipse semi-major axis $a>7$ kpc and $8.5$ kpc for EGS-12823 and EGS-24154, respectively, the underlying stellar disc becomes increasingly dominant. This is indicated by the exponential decline of the surface-brightness profile, together with nearly constant ellipticity and position angle out to $a\sim13$ kpc for both galaxies. We adopt these radial ranges to derive the disc structural parameters. Specifically, we determine the disc scale length $h$ by fitting an exponential profile \citep{Freeman1970} to the surface-brightness distribution, while the disc position angle $\mathrm{PA_{disc}}$ and ellipticity $\epsilon_{\rm disc}$ are estimated following the prescriptions of \citet{Cuomo2019}. Assuming an intrinsically circular and infinitesimally thin disc, we estimate the inclination $i$ of the galaxies. 
At still larger radii, both the ellipticity and position angle begin to vary again, while the surface-brightness radial profile departs from a pure exponential law. These deviations in the outer regions may indicate the presence of additional non-axisymmetric structures and/or low surface-brightness features in the stacked images.

The surface-brightness radial profiles of both galaxies show no clear evidence for a prominent classical bulge. In particular, extrapolating the exponential disc profile toward smaller radii accounts for a substantial fraction of the observed central surface brightness, suggesting that any bulge component is relatively modest compared with the disc and bar.

The values of $h$, $\mathrm{PA_{disc}}$, $\epsilon_{\rm disc}$, and $i$ measured from the stacked images of EGS-12823 and EGS-24154, together with their associated uncertainties, are reported in Table~\ref{tab:discs}.

\begin{table}[]
\caption{Disc properties of the target galaxies.}             
\label{tab:discs} 
\centering                        
\begin{tabular}{c c c}
\hline\hline               
Parameter & EGS-12823 & EGS-24154 \\
\hline                      
$h$ [kpc] & $2.62 \pm 0.03$ & $2.75 \pm 0.10$ \\
$\mathrm{PA_{disc}}$ [degrees] & $102.6 \pm 1.4$ & $151.2 \pm 0.9$ \\
$\epsilon_{\rm disc}$ & $0.223 \pm 0.004$ & $0.206 \pm 0.002$ \\
$i_{\rm thin}$ [degrees] & $39.0 \pm 0.4$ & $37.4 \pm 0.2$ \\
$i_{\rm thick}$ [degrees] & $40.1 \pm 0.4$ & $38.5 \pm 1.2$ \\
\hline
\end{tabular}
\end{table}

\subsection{Bar properties}
\label{sec:bars}

The length and strength of a bar are key observables for characterizing its dynamical significance. The bar length defines the radial extent over which the bar dominates the gravitational potential, while the bar strength quantifies the amplitude of the non-axisymmetric perturbation \citep[e.g.,][]{Lee2020}.

We estimate the bar length using several complementary approaches, including the Fourier decomposition of the deprojected surface-brightness distribution \citep[e.g.,][]{Ohta1990, Aguerri2000}, the radial extent over which the phase angle of the Fourier $m=2$ mode remains approximately constant \citep[e.g.,][]{Debattista2002, Buttitta2022}, and the radial range over which the isophotal position angle is approximately constant within the bar region \citep[e.g.,][]{Aguerri2009, Cuomo2019}. The use of multiple independent diagnostics provides a more robust estimate of the bar length and allows us to assess the systematic uncertainties associated with each method, which is particularly important given the limited spatial resolution of high-redshift observations.

For each galaxy, we deproject the F115W, F200W, and F444W images using the derived disc geometric parameters and perform a Fourier decomposition of the azimuthal surface-brightness distribution in each band.
We derive the radial profiles of the amplitudes of the Fourier modes with $m=0,1,\ldots,6$, together with the phase angle $\phi_2$ of the $m=2$ mode, following the approach of \citet{Aguerri2000}. The resulting profiles exhibit the characteristic behaviour observed in galaxies hosting elongated bisymmetric bars: the even-order Fourier modes have larger amplitudes than the odd-order modes, while the $m=2$ mode displays a prominent peak and an approximately constant phase angle, $\phi_2$, across the bar region. The radial profiles of the relative amplitudes of the $m=2$, $m=4$, and $m=6$ modes for the F444W images of EGS-12823 and EGS-24154 are shown in Fig.~\ref{fig:ellipse} (right panels).

EGS-12823 exhibits a prominent $m=2$ mode extending across the central $\sim7$ kpc. The $m=4$ mode is also significant over this region, with its peak occurring at slightly larger radii than that of the $m=2$ mode. The relative strengths and radial behaviour of these modes point to a more complex non-axisymmetric light distribution, potentially reflecting higher-order distortions within the bar. In contrast, EGS-24154 also shows a prominent $m=2$ mode, while the higher-order modes, $m=4$ and $m=6$, are substantially weaker. The dominance of the $m=2$ mode is consistent with a well-defined bar-like structure that accounts for most of the non-axisymmetric light distribution within the central $\sim7$ kpc.

We determine the bar length $R_{\rm bar/ibar}$ using the bar-to-interbar intensity contrast derived from the Fourier decomposition, following \citet{Aguerri2000}. This method exploits the fact that bars are coherent non-axisymmetric structures dominated by even Fourier modes, whereas the interbar regions exhibit a significantly weaker contribution from these modes. The resulting bar-to-interbar contrast therefore provides a quantitative measure of the radial extent of the bar and has been shown to effectively distinguish the bar-dominated region from the underlying disc in both nearby and high-redshift barred galaxies \citep{Cuomo2019, Roshan2025}. We estimate the uncertainty on $R_{\rm bar/ibar}$ by repeating the analysis using only one half of the galaxy image, following the procedure described by \citet{Cuomo2024}.

In addition, we measure the bar length $R_{\phi_2}$ from the radial extent over which the phase angle of the $m=2$ Fourier mode remains approximately constant within the bar region. Following \citet{Buttitta2022}, we define the bar radius as the radial position where $\phi_2$ deviates by $\Delta\phi_2=10^\circ$ from the phase angle measured at the radius corresponding to the maximum bar-to-interbar contrast. We estimate the uncertainty on $R_{\phi_2}$ using 1000 Monte Carlo simulations that account for the uncertainties in the radial profile of $\phi_2$ derived from the Fourier analysis.

Finally, we estimate the bar length $R_{\rm PA}$ from the radial extent over which the isophotal PA remains approximately constant across the bar region. Barred galaxies typically exhibit a nearly constant PA along the bar, whereas the PA changes at larger radii as the isophotes progressively align with the line of nodes of the galactic disc. Following \citet{Cuomo2019}, we define the bar radius as the radial position where the isophotal PA deviates by $\Delta\mathrm{PA}=5^{\circ}$ from the value measured at the radius corresponding to the maximum ellipticity, as determined from the isophotal analysis of the deprojected image. We estimate the uncertainty on $R_{\rm PA}$ using Monte Carlo simulations that account for the uncertainties in the radial profiles of the PA and $\epsilon$.

We adopt the mean of $R_{\rm bar/ibar}$, $R_{\phi_2}$, and $R_{\rm PA}$ as our fiducial bar length, $R_{\rm bar}$. We estimate the associated uncertainty from the scatter among the three independent measurements, defining the upper and lower uncertainties as the differences between the mean value and the highest and lowest measurements, respectively. The values of $R_{\rm bar/ibar}$, $R_{\phi_2}$, and $R_{\rm PA}$ measured for EGS-12823 and EGS-24154 in the different bands, together with their mean values and associated uncertainties, are reported in Table~\ref{tab:bars}.

We quantify the bar strength, $S_{\rm bar}$, by integrating the relative amplitude of the $m=2$ Fourier mode over the bar region. This provides a quantitative measure of the prominence of the bar relative to the underlying axisymmetric disc, as stronger and more extended bars generally produce larger $m=2$ Fourier amplitudes \citep[e.g.,][]{Ohta1990, Aguerri2009}. The values of $S_{\rm bar}$ measured for EGS-12823 and EGS-24154 in the different bands are reported in Table~\ref{tab:bars}.

\begin{table*}[]
\caption{Bar properties of the target galaxies.}         
\label{tab:bars} 
\centering                        
\begin{tabular}{c c c c c c }
\hline\hline               
Filter & $S_{\rm bar}$ & $R_{\rm bar/ibar}$ & $R_{\phi_2}$ & $R_{\rm PA}$ & $R_{\rm bar}$ \\
& & [kpc] & [kpc] & [kpc] & [kpc] \\
\hline
\multicolumn{6}{c}{EGS-12823}\\
F115W & $0.6^{+0.1}_{-0.1}$ & $5.1\pm0.8$ & $7.0\pm0.7$ & $4.5\pm0.2$ & $5.6^{+1.4}_{-1.0}$ \\
F200W & $0.57^{+0.03}_{-0.03}$ & $5.3\pm0.8$ & $6.4\pm0.6$ & $4.4\pm0.8$ & $5.4^{+1.0}_{-1.0}$ \\
F444W & $0.52^{+0.01}_{-0.04}$ & $5.8\pm0.1$ & $7.2\pm0.7$ & $4.0\pm0.2$ & $5.7^{+1.5}_{-1.7}$ \\
\hline
\multicolumn{6}{c}{EGS-24154}\\
F115W & $0.45^{+0.03}_{-0.04}$ & $6.48\pm0.03$ & $4.1\pm0.2$ & $5.5\pm0.1$ & $5.4^{+1.1}_{-1.3}$ \\
F200W & $0.52^{+0.01}_{-0.04}$ & $5.9\pm0.8$ & $4.48\pm0.05$ & $5.63\pm0.09$ & $5.3^{+0.5}_{-0.8}$ \\
F444W & $0.45^{+0.01}_{-0.01}$ & $6.8\pm0.5$ & $5.1\pm0.3$ & $5.7\pm0.3$ & $5.9^{+0.9}_{-0.8}$ \\
\hline
\end{tabular}
\end{table*}


\subsection{Comparison with observed galaxies}
\label{sec:comparison_observed}

The disc scale lengths measured from the stacked images of EGS-12823 and EGS-24154 are comparable to those reported for massive disc galaxies in the local Universe. For comparison, estimates of the Milky Way disc scale length typically range from $2.6$ to $3.6$ kpc \citep[e.g.,][]{BlandHawthorn2016}.

\begin{figure}
    \centering
    \includegraphics[scale=0.38]{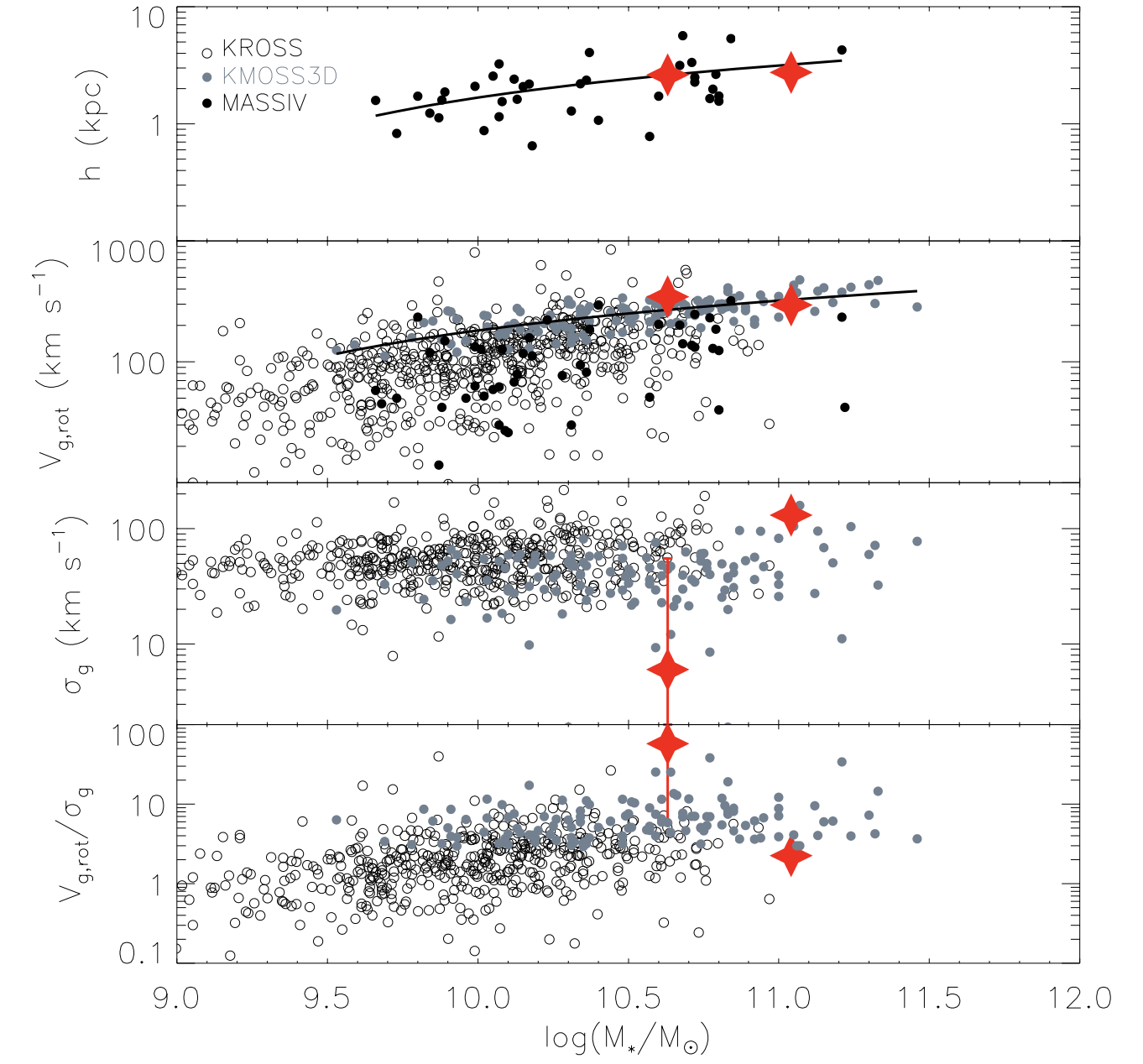}
    \caption{Photometric and kinematic properties of disc galaxies at redshift $0.8<z<1.5$ from the KROSS \citep{Johnson2018}, KMOS$^{3D}$ \citep{Wisnioski2015}, and MASSIV \citep{Epinat2012} surveys. The red stars indicate EGS-12823 and EGS-24154. Solid lines indicate linear fits to the MASSIV (upper panel) and KMOSS$^{3D}$ (second panel) data.} 
    \label{fig:surveys}
\end{figure}

At higher redshift, disc galaxies are generally more compact than their local counterparts. Early studies based on HST imaging reported typical exponential scale lengths of $h\sim1.5$--$2$ kpc for disc galaxies at $z\sim0.5$--$1$ \citep{Elmegreen2004}. More recent analyses of large HST samples and kinematic surveys have similarly shown that galaxies at $z\sim1$ are systematically smaller than local systems, with typical effective radii of $R_{\rm e}\sim2.5$--$3.5$ kpc \citep[e.g.,][]{Sharma2021} corresponding to scale lengths of $h\sim1.5$--$2.0$ kpc, consistent with the values reported by \citet{Elmegreen2004}.
In addition, \citet{Epinat2012} derived effective radii for galaxies in the MASSIV survey and established a relation between galaxy size and stellar mass. Figure~\ref{fig:surveys} compares the disc scale lengths inferred from the effective radii of the MASSIV galaxies as a function of stellar mass with those measured for our two systems. At fixed stellar mass, the scale lengths of our two galaxies are consistent with those of the MASSIV sample. These measurements are also broadly consistent with the overall size evolution observed for late-type galaxies from $z\sim1$ to the present day \citep{vanderWel2014}.

In this context, the values measured for EGS-12823 and EGS-24154 lie within the scatter of systems with similar stellar masses at $z\sim1$, suggesting that they already host well-developed and spatially extended stellar discs. 

The bar lengths measured in the F444W images of EGS-12823 and EGS-24154 are systematically larger than those derived from the F115W and F200W images, by approximately $\sim7\%$. This wavelength dependence is commonly observed in barred galaxies and can be attributed to the fact that longer wavelengths more faithfully trace the underlying old stellar population, which dominates the stellar mass of the bar \citep[e.g.,][]{Gadotti2011, Erwin2019}. In contrast, shorter-wavelength imaging is more strongly affected by recent star formation, dust attenuation, and clumpy structures, which can obscure or distort the outer bar isophotes. Measurements at longer wavelengths, therefore, provide a more reliable estimate of the overall extent of the stellar bar. A similar wavelength dependence of the measured bar size has also been reported in recent studies of nearby barred galaxies covering from UV to MIR using GALEX, CTIO, KPNO, Spitzer observations \citep[e.g.,][]{MenendezDelmestre2024}.

%
We adopt the F444W measurements as our fiducial bar radii. Combining the three independent methods described above, we obtain mean bar radii of $5.7^{+1.5}_{-1.7}$ and $5.9^{+0.9}_{-0.8}$ kpc for EGS-12823 and EGS-24154, respectively. 


These bar lengths lie toward the upper end of the range observed in disc galaxies in the local Universe, where the majority of bars have $R_{\rm bar}\sim2$--$6$ kpc \citep[e.g.,][]{Erwin2005, Aguerri2009, Gadotti2011, Erwin2019}. A similar picture emerges for barred galaxies at intermediate and high redshift, although the comparison depends on stellar mass and sample selection. \citet{LeConte2026a} analysed the bar sizes of a sample of galaxies spanning $1<z<4$, finding no significant evolution in the bar-length distribution over this redshift interval and a mean $R_{\rm bar}\sim3.5$ kpc, after rescaling their measurements to our adopted cosmology. In their sample, only a small fraction ($\sim10\%$) of galaxies at $1<z<1.5$ host bars longer than $\sim5$ kpc. Our measurements therefore place EGS-12823 and EGS-24154 toward the upper end of the bar-length distribution at $z\sim1$--$1.5$. On the other hand, \citet{Kim2021} investigated a sample of 379 barred galaxies at $0.2<z<0.83$ and found a strong dependence of bar length on stellar mass. For galaxies at $z>0.5$ with stellar masses of 
$\log (M_\star/M_\odot)\sim11$, they reported a median bar radius of $\sim 5.5$ kpc, comparable to the  values of the bar lengths measured for EGS-12823 and EGS-24154.


The bar strength measured in the F444W images of EGS-12823 and EGS-24154 is $S_{\rm bar}\sim0.5$, which is typical of strong bars in nearby disc galaxies \citep{Cuomo2019}.





Combining the measured disc scale and bar lengths yields $R_{\rm bar}/h\sim2.1$, placing our galaxies toward the upper end of the bar-to-disc size ratios observed at intermediate redshift \citep[see][]{Kim2021}. At the same time, this value is consistent with those measured in nearby barred galaxies, for which typical ratios span $R_{\rm bar}/h\sim1$--$3$, with strongly barred systems preferentially occupying the upper end of this range \citep[e.g.,][]{Aguerri2009, Gadotti2011, Erwin2019}.

In the local Universe, values of $R_{\mathrm{bar}}/h \gtrsim 1.5$--$2$ are commonly associated with longer and stronger bars \citep[e.g.,][]{Gadotti2011, Erwin2019, Aguerri2023}, in broad agreement with theoretical models of bar evolution \citep{Athanassoula2003}. Our measurements are, therefore, showing the presence of large, dynamically significant bars in these systems, suggesting that, by $z\sim1$, at least some massive spiral galaxies had already developed well-established disc structures capable of hosting prominent bars, that are similar in relative size to those observed in evolved systems in the local Universe. This scenario can be further investigated using large-volume cosmological simulations. 

\subsection{Comparison with simulated barred galaxies}
\label{sec:comparison_simulated}

\begin{figure}
    \centering
    \includegraphics[scale=0.7]{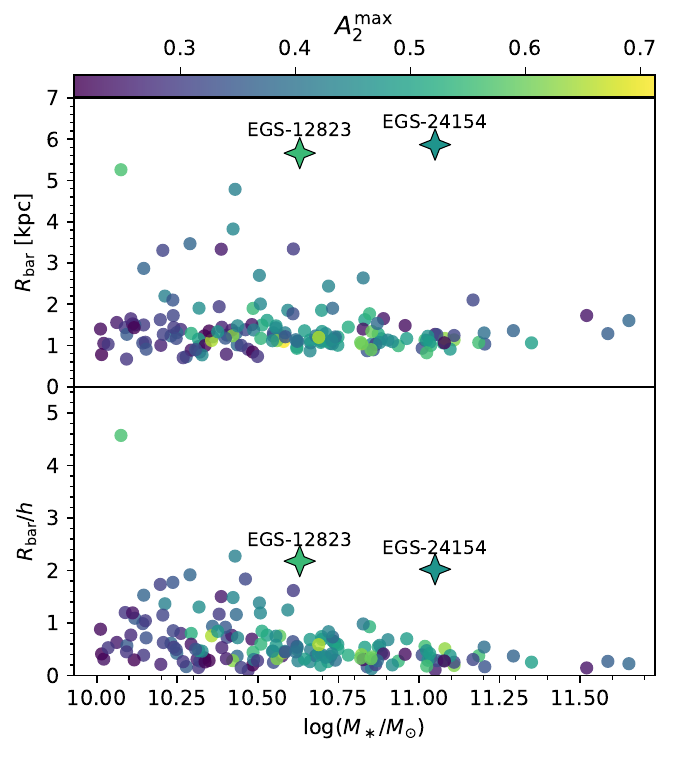}
    \vspace{-0.2cm}
    \caption{Bar length and bar-to-disc size ratio as a function of the stellar mass for a sample of barred galaxies at redshift $z = 1.2$ from TNG50. The points are colour-coded according to the bar strength. EGS-12823 and EGS-24154 aremasked by the stars.} 
    \label{fig:tng}
\end{figure}

Using the Auriga cosmological simulations, \citet{Fragkoudi2025} showed that bars forming at higher redshifts tend to occupy a larger fraction of their host discs than those forming at later epochs. In these simulations, early-forming bars are already relatively extended compared with the disc scale length at the time of their formation. The ratio $R_{\rm bar}/h$ then decreases towards lower redshift, as the disc scale length grows more rapidly than the bar itself during the subsequent evolution of the galaxy.

We focus on barred galaxies at redshift $z = 1.2$ in the TNG50-1 run of the IllustrisTNG simulation \citep{TNG501}. The main aim is to determine whether prominent, fully evolved bars exist at this redshift in the simulation and to assess whether it can reproduce barred galaxies similar to EGS‑12823 and EGS‑24154. 

We identify barred galaxies following the prescription of \citet{habibi2024}, which we briefly summarize here. We first select galaxies with stellar masses above $\log (M_\star/M_\odot)>10$. We then identify disc-dominated systems by requiring the ratio of rotational to total kinetic energy to exceed a specified threshold. Additional criteria based on the vertical thickness of the stellar distribution, derived from the eigenvalues of the moment-of-inertia tensor, are applied to ensure that the selected galaxies have disc-like morphologies. Among these disc galaxies, we identify bars by analysing the radial profile of the $m=2$ Fourier amplitude $A_2$ of the stellar mass distribution. Barred galaxies are characterized by a prominent local maximum $A_2^{\rm max}$ in this profile. We classify a galaxy as barred if $A_2^{\rm max}\geq0.2$, finding 163 barred systems.

We measure the bar length of the TNG50 galaxies using the Fourier-decomposition method applied to the stellar mass surface density distribution, following \citet{Aguerri2000}. To get the disc scale length, we first determine the radius $r_{90}$ enclosing $90\%$ of the total stellar mass. We then fit an exponential surface-density profile, $\Sigma(R)\propto e^{-R/h}$, over the radial range $[r_{90}/2,r_{90}]$, and derive $h$ from the best-fitting profile.

The results are presented in Fig.~\ref{fig:tng}. The top panel shows the bar length as a function of stellar mass for our sample of 163 barred galaxies. Only seven systems have bar radii larger than $3$ kpc, and all of them have stellar masses $\log (M_\star/M_\odot)<10.65$. Thus, the TNG50 simulation does not contain massive galaxies hosting long bars comparable in size to those observed in EGS-12823 and EGS-24154. In this respect, our two observed galaxies stand out as clear outliers relative to the simulated barred population. However, a more meaningful comparison is provided by $R_{\rm bar}/h$, shown for the simulated galaxies in the bottom panel. In this representation, the discrepancy between the observed and simulated systems, particularly for EGS-12823, is reduced. Nevertheless, TNG50 still fails to reproduce massive galaxies hosting bars as extended as that of EGS-24154. This result is consistent with previous studies showing that bars in TNG50 are systematically shorter than those inferred from observations \citep{Frankel2022, habibi2024}.

\section{Stellar and ionized-gas kinematics} 
\label{sec:kinematics}

We analyse the NIRSpec spectroscopic data of EGS-12823 and EGS-24154 to infer the spatially resolved kinematics of both the stars and of the ionized gas.

\subsection{Velocity fields and velocity dispersion maps} 
\label{sec:maps}

We spatially bin the data cubes to obtain reliable measurements of the line-of-sight (LOS) velocity and velocity dispersion of both the stellar and ionized-gas components. We use the {\sc PowerBin} algorithm developed by \citet{Cappellari2025}, which adaptively combines neighboring spaxels while preserving the highest possible spatial resolution. This approach is particularly well suited to IFU observations of high-redshift galaxies, where cosmological surface-brightness dimming produces strong spatial variations in the S/N across the field of view. The adaptive binning scheme groups spaxels to achieve an approximately uniform target S/N, enabling robust kinematic measurements in the low surface-brightness outer regions without unnecessarily degrading the spatial resolution in the higher surface-brightness central regions. We estimate the S/N from line-free regions of the stellar continuum and adopt a target value chosen to ensure stable spectral fits with the {\sc Penalized Pixel Fitting} algorithm ({\sc pPXF}; \citealt{Cappellari2017, Cappellari2023}).

We analyse the spectrum of each bin by simultaneously modelling the stellar continuum and absorption lines, together with the emission lines from the ionized gas. We fit the rest-frame wavelength range $\lambda_{\rm rest}=4180$--$5800$ \AA\ covering the \ion{Mg}{i}$\lambda\lambda5167,5173,5184$ absorption-line triplet and including the H$\beta$, [\ion{O}{iii}]$\lambda\lambda4960,5008$, and [\ion{N}{i}]$\lambda\lambda5199,5202$ emission lines. 

The stellar component is represented as a non-negative linear combination of simple stellar population (SSP) templates, convolved to match the spectral resolution of the NIRSpec observations (see Paper II for details). We adopt the synthetic SSP library from Flexible Stellar Population Synthesis (FSPS, \citealt{Conroy2009,Conroy2010}), assuming a \citet{Salpeter1955} initial mass function and MESA Isochrones and Stellar Tracks (MIST, \citealt{Choi2016}). The SSP templates are sampled on an age-metallicity grid, comprising 38 age bins spanning 1~Myr to 5~Gyr and 8 metallicity bins covering ${\rm [M/H]}=-1.75$ to $0$~dex. The maximum age is limited by the age of the Universe at $z\sim1.2$, with an additional 200~Myr buffer.

\begin{figure}[t!]
    \centering
    \includegraphics[width=0.23\textwidth]{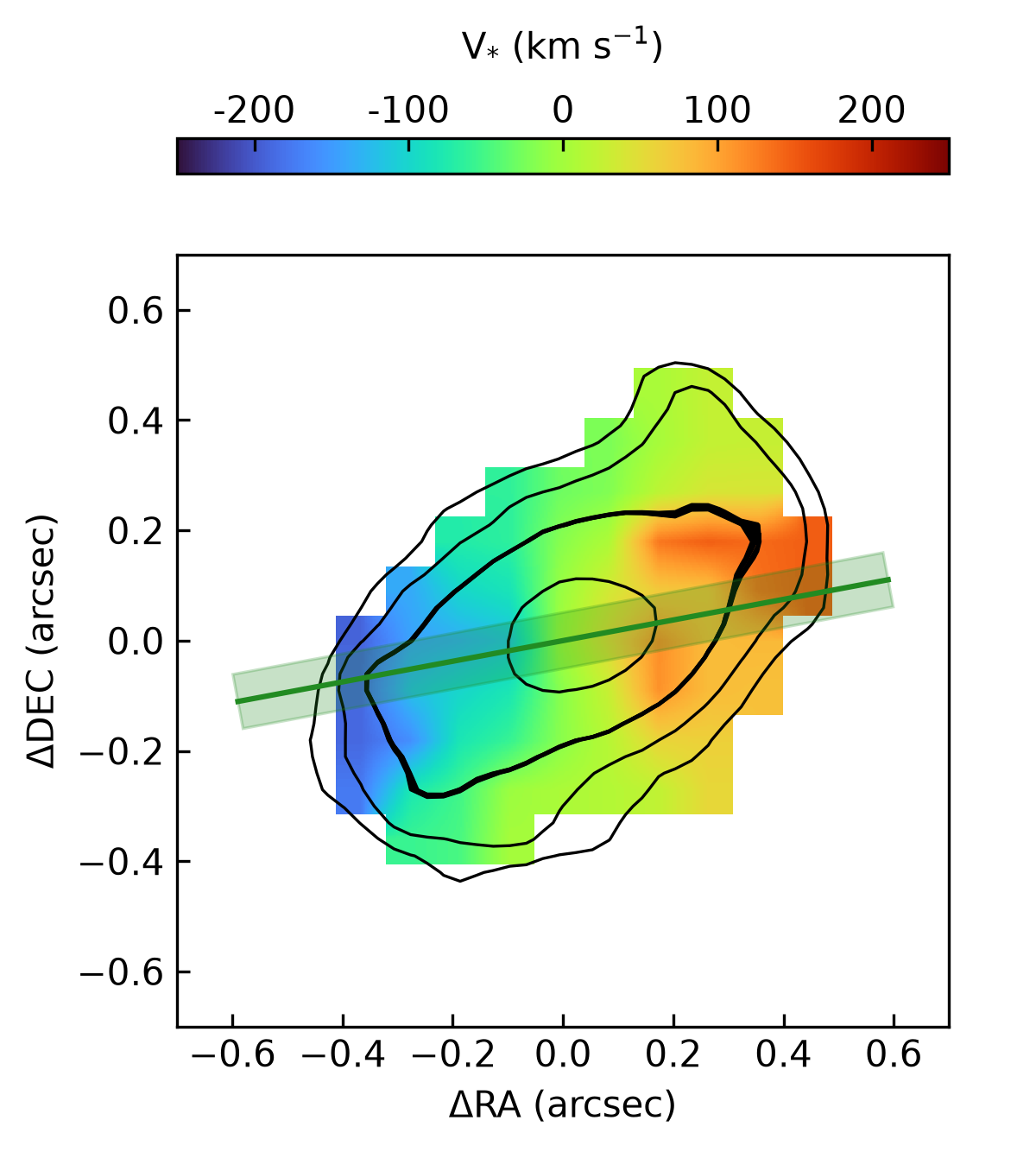}
    \hfill
    \includegraphics[width=0.23\textwidth]{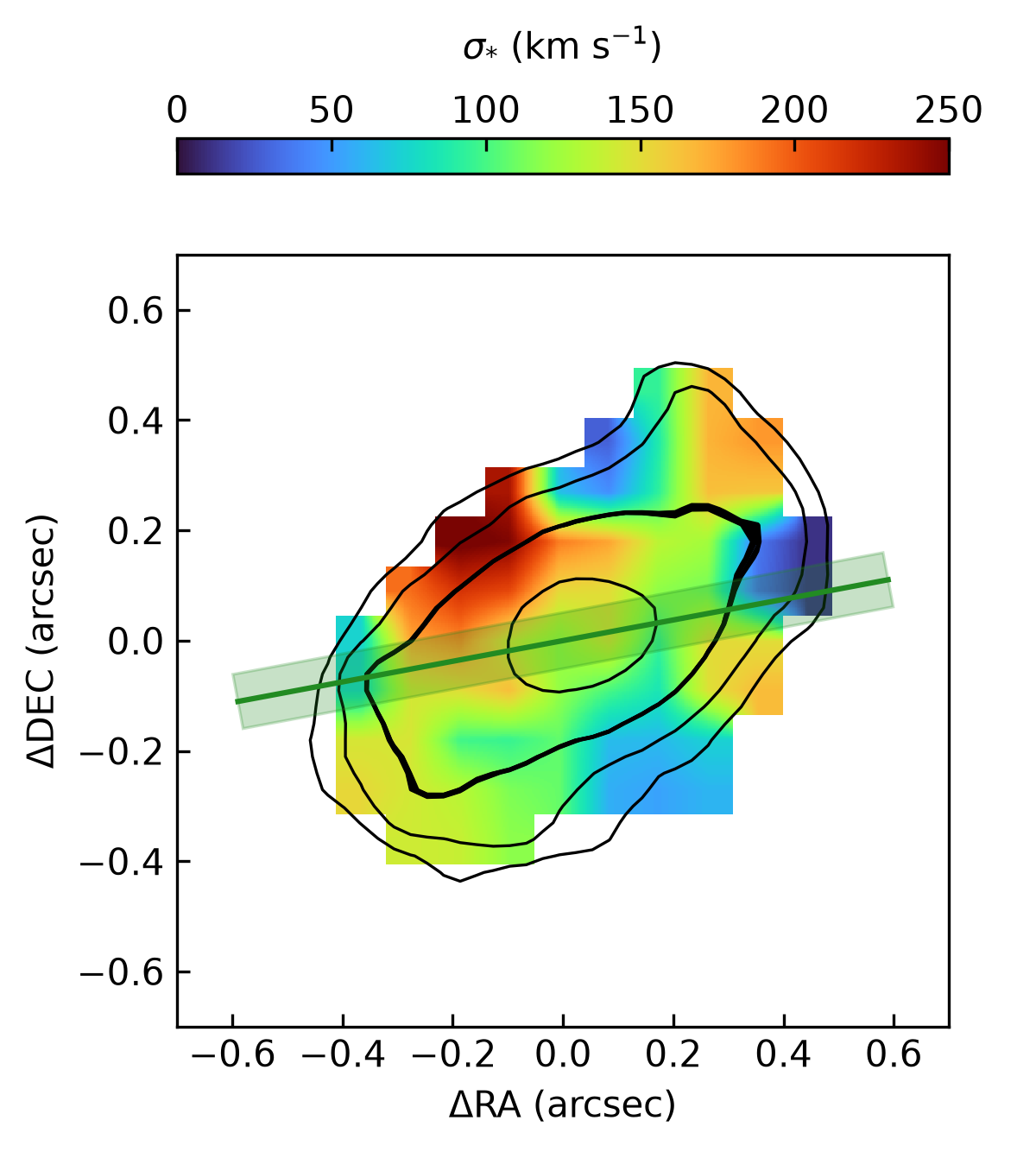}
    \vspace{0.5cm}
    \includegraphics[width=0.23\textwidth]{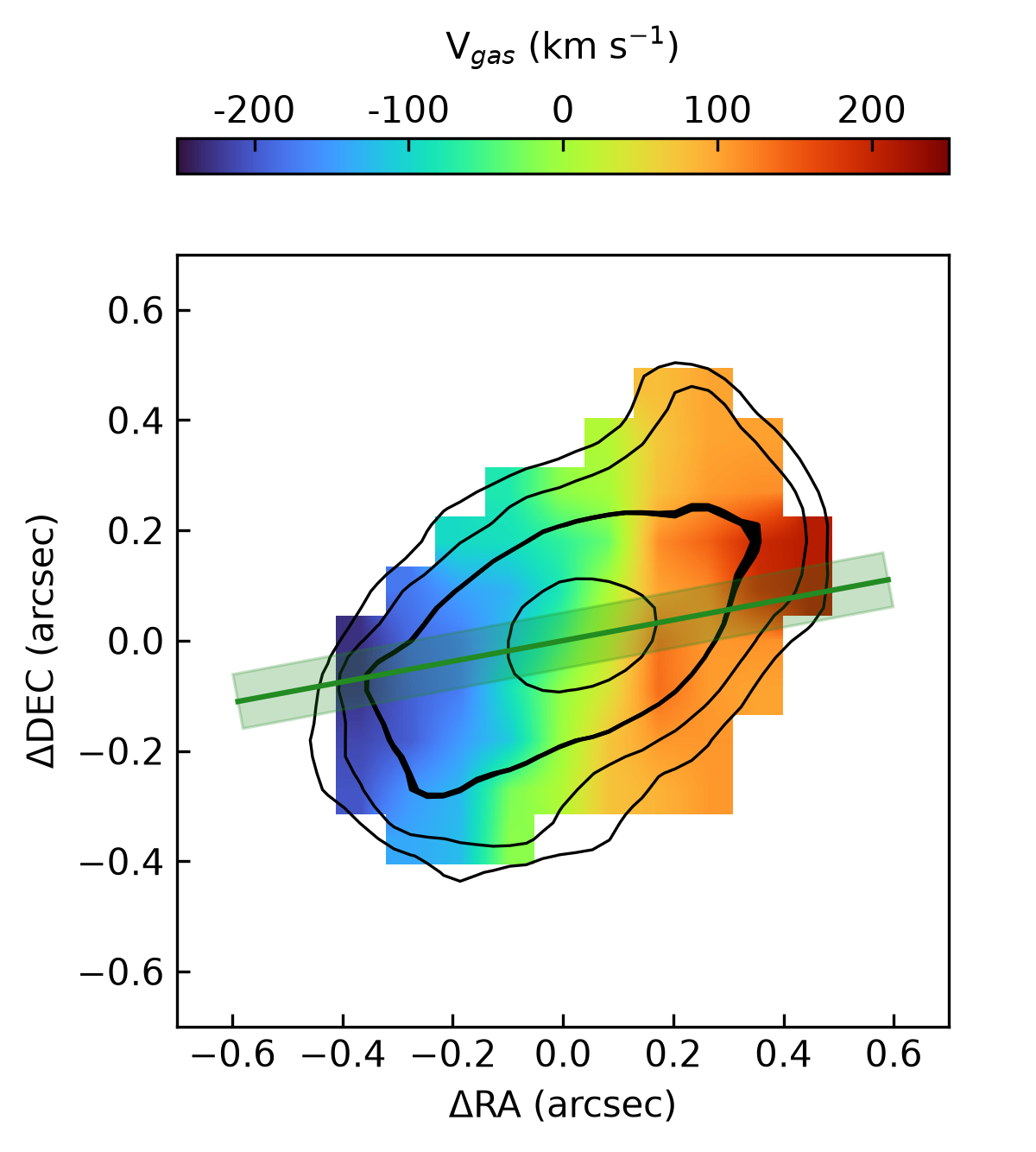}
    \hfill
    \includegraphics[width=0.23\textwidth]{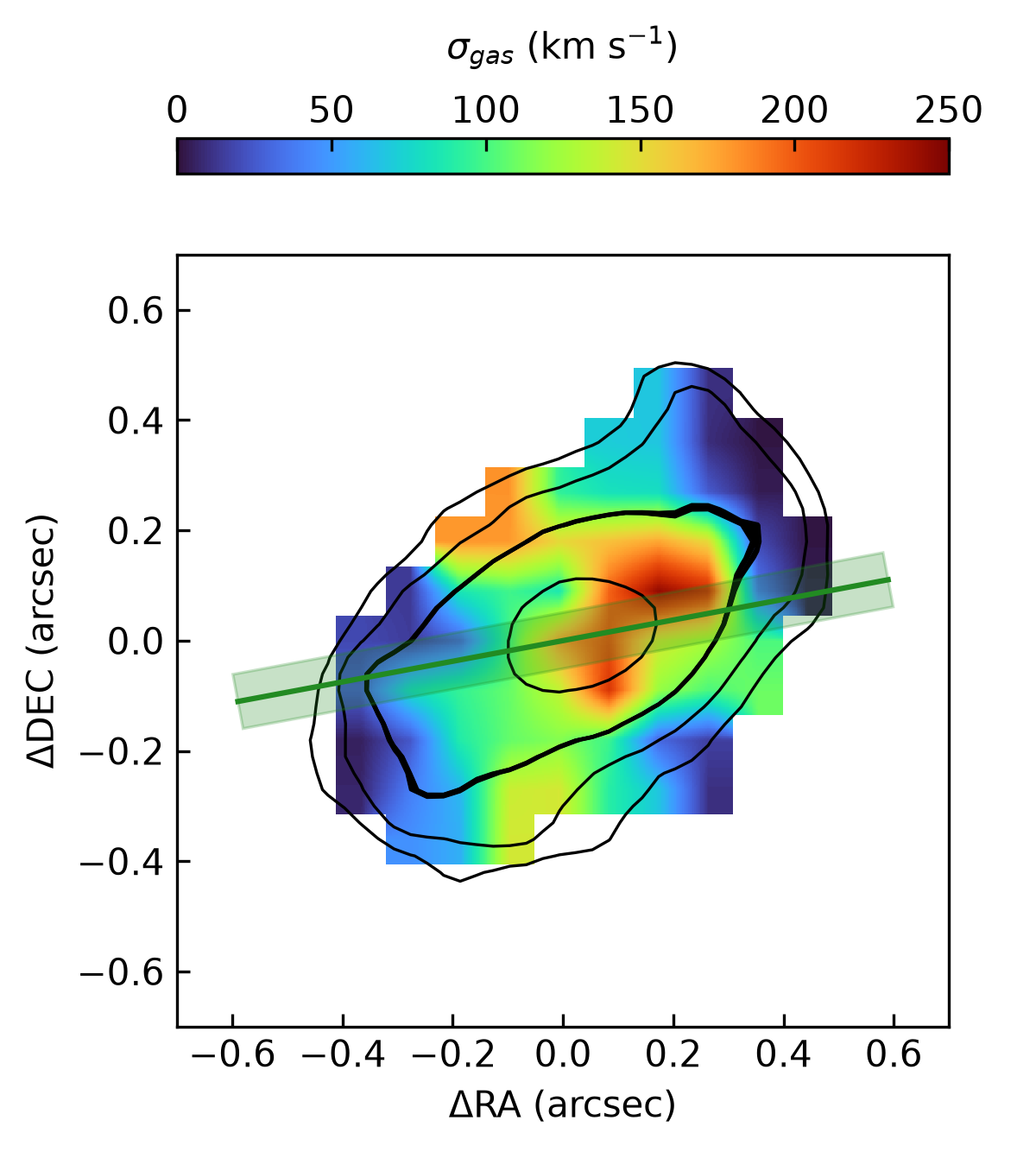}
    \vspace{-0.6cm}
    \caption{Stellar and ionized-gas kinematics of EGS-12823. LOS velocity (left panels) and velocity dispersion (right panels) of the stellar (top panels) and ionized-gas components (bottom panels). The isocontours are the same as in Fig.~\ref{fig:images} with the thick one delineating the bar region. The green continuous line shows the major axis of the disc. North is up and East left.}
    \label{fig:egs-12183_kinematics}
\end{figure}

\begin{figure}[h]
    \centering
    \includegraphics[width=0.23\textwidth]{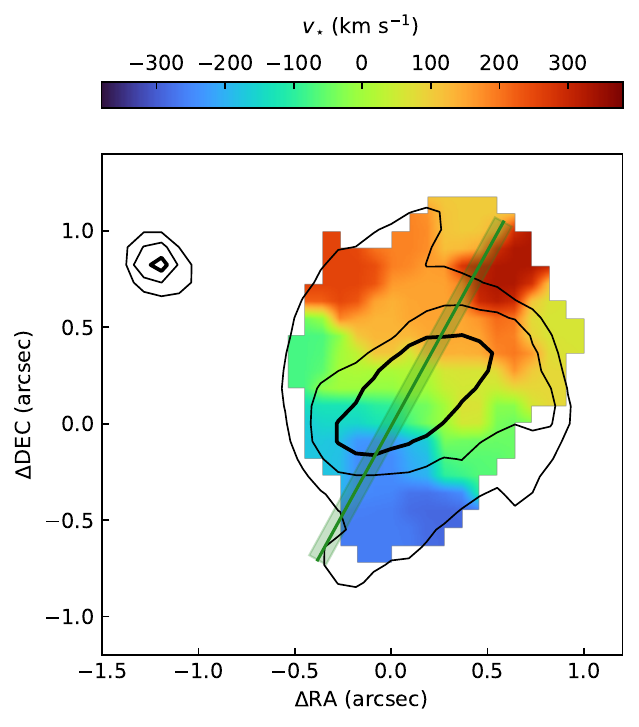}
    \hfill
    \includegraphics[width=0.23\textwidth]{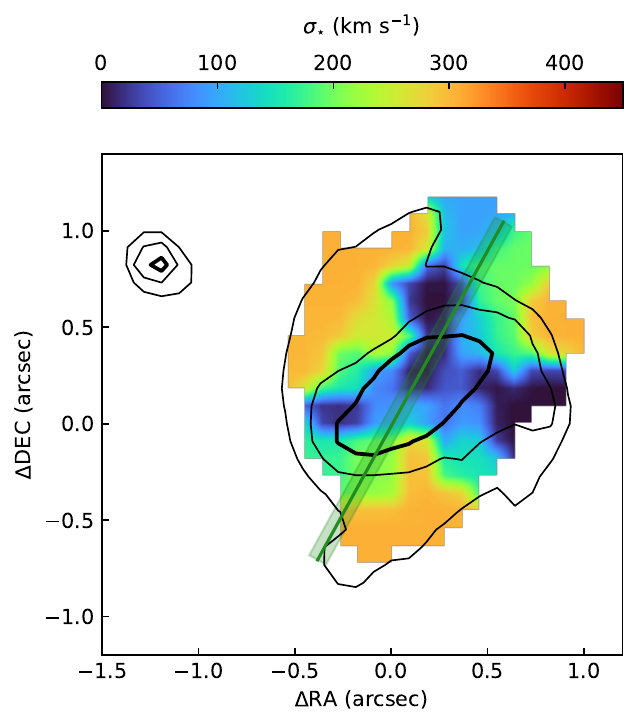}
    \vspace{0.5cm}
    \includegraphics[width=0.23\textwidth]{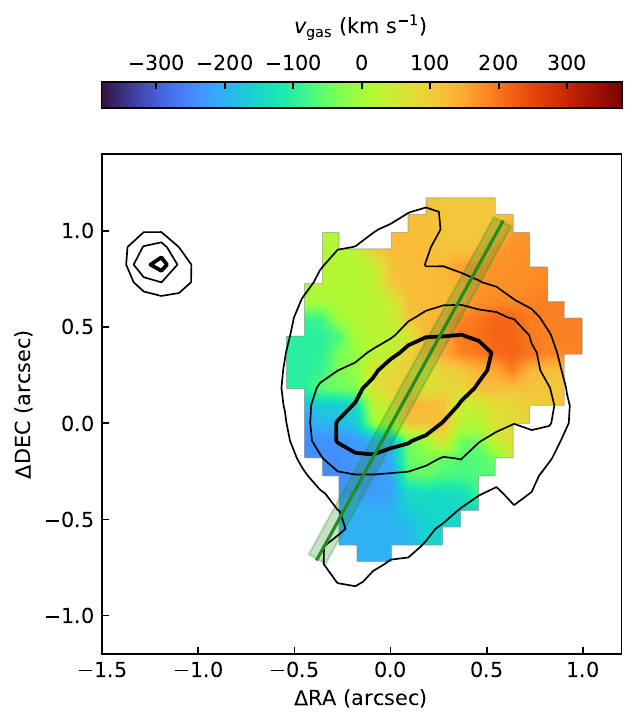}
    \hfill
    \includegraphics[width=0.23\textwidth]{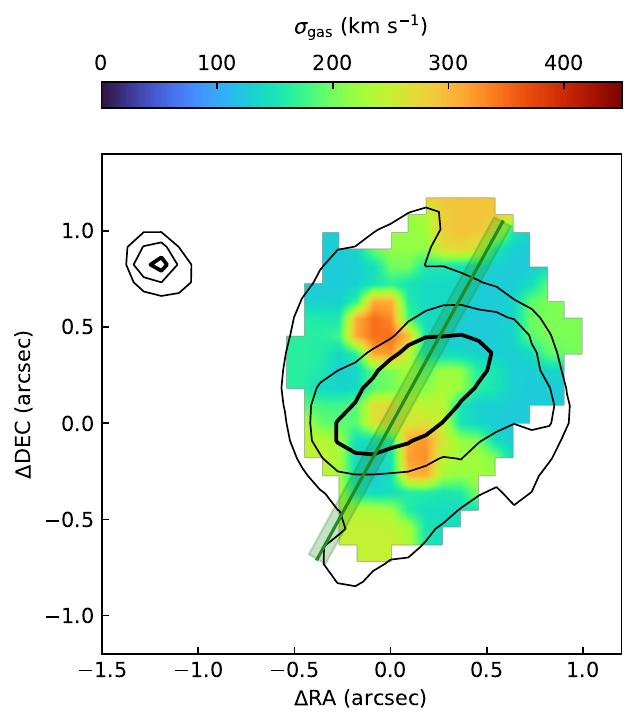}
    \vspace{-0.6cm}
    \caption{Same as in Fig.~\ref{fig:egs-12183_kinematics}, but for EGS-24154.}
    \label{fig:egs-24154_kinematics}
\end{figure}

The maps of the LOS velocity $v_\star$ and velocity dispersion $\sigma_\star$ of the stars, as well as the LOS velocity $v_{\rm g}$ and velocity dispersion $\sigma_{\rm g}$ of the ionized gas of EGS-12823 and EGS-24154 were obtained by using the software SPAN \citep[][]{Gasparri2026}, and are shown in Figs. \ref{fig:egs-12183_kinematics} and \ref{fig:egs-24154_kinematics}, respectively. 
We estimate the errors on the kinematic parameters in each bin by fitting 100 perturbations of the spectrum with the noise. They range between 10 and 20 \kms\ in the inner and 60 and 70 \kms\ in the outer regions for $v_\star$ and $\sigma_\star$ and between 12 and 30 \kms\ in the inner and 40 and 50 \kms\ in the outer regions for $v_{\rm g}$ and $\sigma_{\rm g}$. 

The stellar and ionized-gas velocity fields of EGS-12823 exhibit a large-scale rotational pattern, characterized by a smooth velocity gradient across the galaxy. Along the major axis, $v_\star$ rises approximately linearly, reaching $\sim150$ \kms\ at the outermost observed radius of 3.8 kpc, while $v_{\rm g}$ flattens at $\sim220$ \kms. Along the minor axis, we measure a mild velocity rotation out to $v_\star\sim30$ and $v_{\rm g}\sim100$ \kms\ for the stellar and ionized-gas components, respectively. The presence of a non-negligible velocity gradient along the minor axis, particularly in the ionized gas, indicates the contribution of non-circular motions in addition to the dominant rotational component. 
The stellar and ionized-gas velocity-dispersion maps are characterized by central peaks of $\sim140$ and $\sim200$ \kms, respectively. 

The value of $\sigma_\star$ remains almost constant within the central 3.0 kpc along both the major and minor axes, whereas $\sigma_{\rm g}$ exhibits a sharp decline, dropping to values of approximately $\sim10$ \kms in the outermost regions.

The stellar and ionized-gas velocity fields of EGS-24154 are characterized by a nearly linear rise in rotation velocity, reaching $v_\star \simeq v_{\rm g} \sim 300$ \kms within the inner 4.3 kpc along the major axis. At larger radii, the rotation curves slightly decrease out to the outermost observed radii of 8.5 kpc for the stellar and ionized-gas components. Along the minor axis, non-zero velocities are observed for both stars and ionized gas, reaching $v_\star\sim100$ and $v_{\rm g}\sim150$ \kms, respectively. As for EGS-12823, the presence of non-zero velocities along the minor axis is a signature of the presence of non-circular motions. 
The stellar and ionized-gas velocity-dispersion maps show markedly different spatial distributions. Along both the major and minor axes, $\sigma_\star$ increases from $\sim50$ to $\sim250$ \kms, whereas $\sigma_{\rm g}$ reaches $\sim200$ \kms in the central regions and then decreases sharply to $\sim50$ \kms at radii beyond 5 kpc. 
The minor axis exhibits systematically elevated gas velocity dispersions over a broad radial range, with a significantly shallower radial decline than along the major axis. This behaviour points to enhanced turbulent and/or non-circular motions within the bar region, likely driven by bar-induced gas inflows and shocks associated with the non-axisymmetric bar potential. 


For both galaxies, the kinematic maps extend only slightly beyond the bar region. The isovelocity contours deviate substantially from the parallel or radially oriented patterns expected for circular rotation with a linearly rising or flat rotation curve, suggesting the presence of significant non-circular motions. Indeed, the velocity fields of both stars and ionized gas appear to be more closely aligned with the bar position angle than with the major axis of the large-scale disc inferred from the photometric analysis.
Similar features have been observed in nearby barred galaxies, where non-circular motions induced by the bar can significantly distort the inner stellar velocity field \citep[e.g.,][]{Bureau2005, Baek2025}. We therefore adopt the ionized-gas velocities measured along the photometric major axis in the disc region as a proxy for circular velocity at large radii. We average the LOS velocities measured on both sides of the galaxy and deproject the resulting mean value by adopting the thin disc inclination (see Tab. \ref{tab:discs}). For radii larger than 3 kpc for EGS-12823 and between 3.5 and 5.5 kpc for EGS-24154 along the major axis, we derive $v_{\rm g,rot}=345 \pm 32$ and $295 \pm 33$ \kms\ for EGS-12823 and EGS-24154, respectively. The corresponding mean values of $\sigma_{\rm g}$ are $6^{+49}_{-6}$ and $131 \pm 4$ \kms. The very outer part of the disc of EGS-24154 shows an enhanced velocity dispersion possibly due to the effect of the AGN, which we therefore exclude from the kinematical analysis. Following the prescription of \cite{Wisnioski2015}, we derived the ratios between the deprojected rotation velocity and LOS velocity dispersion in the disc region measured along the major axis, obtaining $v_{\rm g, rot}/\sigma_{\rm g} \sim 50$ and $\sim 2$ for EGS-12823 and EGS-24154, respectively, indicating that their gaseous component is rotation supported (see Fig.~\ref{fig:surveys}). 


Overall, the stellar and ionized-gas kinematics indicate that both EGS-12823 and EGS-24154 host rotation-supported discs, with clear signatures of non-circular motions in their central regions that are associated with their prominent bar structures. However, the two galaxies exhibit some differences in their kinematic properties. EGS-12823 displays relatively regular large-scale rotation, whereas the large gas velocity dispersion in the outer part of the disc of EGS-24154 suggests a stronger contribution from turbulent motions and/or non-circular motions.

\subsection{Comparison with observed galaxies at $z \sim 1$}

To place our galaxies in the context of star-forming systems at $z\sim1$, in Fig.~\ref{fig:surveys} we compare  $v_{\rm g,rot}$, the corresponding value of $\sigma_{\rm g}$, and the ratio $v_{\rm g,rot}/\sigma_{\rm g}$ of their ionized-gas components with measurements for galaxies at $0.8<z<1.5$ from the KROSS \citep{Johnson2018}, KMOS$^{3D}$ \citep{Wisnioski2015}, and MASSIV surveys \citep{Epinat2012}. 
We find that all three kinematic diagnostics lie within the observed scatter of galaxies with similar stellar masses. This indicates that, although the absolute rotation velocities of our galaxies are relatively high, they remain consistent with the expected values for systems of comparable stellar mass. However, this does not necessarily imply that the two systems share the same internal dynamics, as the comparison is based on gas kinematics measured in the outer disc regions, which may not fully reflect the differences across the entire extent of the galaxies.

Beyond the comparison with the ionized-gas kinematics of star-forming galaxies at similar redshifts, our observations also provide an opportunity to investigate the relationship between the stellar and gaseous components in barred galaxies at $z\sim1$. Spatially resolved comparisons of stellar and ionized-gas kinematics at these redshifts remain relatively scarce. Previous studies have explored this relationship in samples of galaxies at intermediate and high redshifts \citep[e.g.][]{Bezanson2018, Ubler2024}, providing important insights into the different dynamical properties of their stellar and gaseous components. Our observations extend these comparisons to barred systems, allowing us to explore how the kinematics of the two components relate to the presence of prominent non-axisymmetric structures at Cosmic Noon.

The structural and kinematic properties of both EGS-12823 and EGS-24154 point to dynamically mature systems at $z\sim1.2$. Their disc scale lengths are consistent with those of star-forming galaxies at similar redshifts, while their bar lengths lie toward the upper end of the observed distribution, indicating the presence of prominent non-axisymmetric structures. Moreover, the deprojected rotation velocities and LOS velocity dispersions of the ionized gas are consistent with those measured for galaxies of comparable stellar mass, suggesting that these systems broadly follow the scaling relations established at this epoch. Taken together, these results indicate that, despite being observed at a relatively early cosmic time, both galaxies already host well-developed stellar discs and dynamically significant bars. This provides evidence that the physical processes responsible for the formation and evolution of large-scale disc structures and bars were already well established by $z\sim1$. 


\section{Discussion}
\label{sec:discussion}

The results presented in this work provide new insights into the structural and dynamical state of barred galaxies at high redshift. By combining high-resolution NIRCam photometry with spatially-resolved NIRSpec kinematics, we have shown that EGS-12823 and EGS-24154 host large-scale stellar bars embedded in well-developed discs.
Both galaxies are selected from the sample presented by \citet{Guo2023}, which was designed to identify some of the most visually prominent barred galaxies at high redshift. As a consequence, that sample is inherently biased toward strong, large-scale bars that are more readily identified through morphological analysis. This selection favours dynamically evolved barred systems with high bar contrast and relatively regular disc structures, whereas weaker, shorter, or more clumpy bars may remain undetected because of observational limitations. Therefore, the galaxies analysed here should not necessarily be regarded as representative of the broader barred galaxy population at $z\sim1$, but rather as particularly prominent and well-developed examples of early bar formation.

In the following, we discuss the implications of our findings for the onset of bars, their connection to disc assembly, and the role of internal and external processes in shaping barred galaxies during the early stages of cosmic evolution.


Both galaxies exhibit clear large-scale rotation in their stellar and ionized-gas components, with velocity amplitudes consistent with those observed in massive disc galaxies. At the same time, the ionized gas displays relatively high velocity dispersions in the bar regions. These values are significantly higher than those typically measured in nearby spiral galaxies \citep[][]{Pizzella2004,Epinat2008,Falconbarroso2017}, but are consistent with the dynamically warmer, more turbulent, and gas-rich discs observed at $z\sim1$--$2$ \citep[][]{ForsterSchreiber2009, Wisnioski2015, Ubler2019}.

In the local Universe, bar formation is generally associated with dynamically cold, rotationally supported discs, in which global instabilities can efficiently amplify non-axisymmetric perturbations \citep{Athanassoula2003}. Early theoretical studies therefore suggested that the high levels of turbulence characteristic of high-redshift discs could inhibit the formation and growth of large-scale bars \citep[e.g.,][]{Kraljic2012}.
However, more recent simulations have challenged this view. High-resolution models of gas-rich, turbulent discs demonstrate that bars can form even in dynamically warm systems, particularly when the baryonic component dominates the inner gravitational potential \citep[e.g.,][]{BlandHawthorn2024}. In these simulations, turbulence does not necessarily suppress bar formation and may instead promote or accelerate the development of bar instabilities, leading to the rapid emergence of large-scale non-axisymmetric structures on relatively short timescales.

The estimate of the Efstathiou--Lake--Negroponte (ELN) stability parameter further supports this picture. The ELN parameter is defined as $\epsilon = v_{\rm max}/\sqrt{G M_{\rm disc}/h}$, where $v_{\rm max}$ is the maximum rotation velocity, $M_{\rm disc}$ is the disc mass, and $h$ is the disc scale length \citep{Efstathiou1982}. The parameter suggests that galaxies with $\epsilon \leq 1.1$ are bar-unstable,
while galaxies with $\epsilon > 1.1$ are stable against bar formation. We assume $v_{\rm max} = v_{\rm g,rot}$ and define the disc mass as $M_{\rm disc} = M_\star + M_{\rm gas}$, combining the total stellar mass $M_\star$ \citep{Guo2023} and the molecular gas mass $M_{\rm gas}$. The total stellar mass is taken as the full stellar component since neither object shows a prominent bulge (see Fig.~\ref{fig:images}). For the galaxy EGS-12823 we obtain an estimate of the molecular gas content of $\log(M_{\rm gas}/M_\sun) = 10.23$, adopting the prescriptions by \cite{Wang2024b}. For the galaxy EGS-24154 we use the estimate of the molecular gas content obtained by \cite{Tacconi2013}, giving $\log(M_{\rm gas}/M_\sun) = 10.66$. This assumption leads to a $\epsilon=1.1$ for EGS-12823 and $\epsilon=0.6$ for EGS-24154, indicating that both galaxies lie within the globally unstable regime for bar formation. Accounting for all gas phases in $M_{\rm disc}$ would further decrease the ELN parameter, making the discs even more susceptible to global bar instabilities. 
In this context, the coexistence of a dynamically warm disc and a prominent bar is particularly significant, providing observational evidence that bar formation and long-term survival are not necessarily restricted to dynamically cold discs. Instead, these results suggest that the conditions governing bar formation at high redshift are more complex than previously thought, depending not only on the level of turbulence but also on the mass distribution and overall dynamical state of the host disc.

%


Like the other barred galaxies studied by \citet{Guo2023}, both EGS-12823 and EGS-24154 have nearby companions, raising the possibility that external perturbations, such as tidal interactions or minor mergers, may have contributed to inducing bar formation and/or enhancing bar strength. Interaction-driven bars are expected to form rapidly and can reach substantial amplitudes on relatively short timescales. Numerical simulations have shown that tidal perturbations can trigger bar instabilities and accelerate bar growth compared with purely secular evolution, leading to extended and dynamically prominent bars at relatively early times \citep[e.g.,][]{Berentzen2004, Lang2014, Zheng2025,Fragkoudi2025}.

The relatively large values of $R_{\rm bar}\sim6$ kpc, $R_{\rm bar}/h\sim2.1$, and $S_{\rm bar}\sim0.5$ of EGS-12823 and EGS-24154 may be naturally explained if the bars have been amplified by gravitational interactions. Although a tidal origin could account for the rapid growth required to produce such extended structures by $z\sim1$, an internally driven origin cannot be ruled out. The substantial stellar masses ($\log (M_\star/M_\odot)\sim11$) and well-developed, rotationally supported discs indicate that these galaxies are massive and sufficiently dynamically cold to support the spontaneous formation of bars. In this scenario, the bars may have formed early through internal instabilities and subsequently undergone rapid growth through secular angular-momentum redistribution, potentially enhanced by tidal interactions.

Bars are known to grow in length and strength through secular evolution. As a consequence, dynamically evolved bars tend to be longer in units of the disc scale length and to exhibit larger non-axisymmetric amplitudes \citep{Aguerri2009, Erwin2018}.
Although not extreme, the bar lengths, bar-to-disc size ratios, and bar strengths of EGS-12823 and EGS-24154 are comparable to those measured in massive disc galaxies in the local Universe. This suggests that the bars in these systems have already reached sizes and strengths characteristic of dynamically evolved bars, leaving limited room for substantial further growth without becoming among the largest bars observed to date.
The subsequent structural evolution of these systems may follow different evolutionary pathways, depending on how the bars and their host discs grow over cosmic time. One possibility is that bars reach most of their final extent at early epochs, while their host discs continue to grow through subsequent gas accretion and star formation. In this scenario, the bar-to-disc size ratio would gradually decrease with time. This behaviour is consistent with some of the evolutionary pathways found in the Auriga cosmological simulations \citep{Fragkoudi2025}, where bars formed at high redshift can already be relatively extended and undergo limited subsequent growth, while their host galaxies continue to evolve. Assuming that our galaxies follow this evolutionary pathway, their disc scale lengths could increase towards values typical of present-day massive spirals ($h\sim3.5$ kpc), while their bar lengths remain approximately unchanged.

An alternative scenario is that bars and their host discs grow together, maintaining an approximately constant bar-to-disc size ratio over cosmic time. Observational evidence supporting this possibility comes from \citet{Kim2021}, who found that the normalized bar lengths ($R_{\rm bar}/h$) of galaxies at $0.2<z<0.84$ show no clear cosmic evolution and are comparable to those measured in the local Universe. More recently, \citet{LeConte2026a} extended this analysis to higher redshifts using JWST observations, finding that the bar length increases towards lower redshifts while the normalized bar length ($R_{\rm bar}/R_{90}$) remains approximately constant over $z\sim0.2-3.5$. This suggests that bars and their host discs may grow at similar rates over a substantial fraction of cosmic history.

In this context, the measured $R_{\rm bar}/h\sim2.1$ of EGS-12823 and EGS-24154 is particularly interesting. This value lies within the range observed in nearby barred galaxies ($R_{\rm bar}/h\sim1-3$) and overlaps with the values reported by \citet{Kim2021} at $0.2<z<0.84$ ($R_{\rm bar}/h\sim0.5-2.5$). Thus, our measurements are consistent with the possibility that the relative sizes of bars and discs were already established by $z\sim1.2$ and have remained broadly similar since then. Although our two galaxies cannot establish the evolutionary pathway followed by barred galaxies as a population, their structural properties provide further evidence that prominent bars with sizes relative to their host discs comparable to those observed in the local Universe were already in place at Cosmic Noon.

\section{Conclusions}
\label{sec:conclusions}

We have presented a detailed photometric and kinematic analysis of EGS-12823 and EGS-24154, two massive barred galaxies at $z \sim 1.2$, based on NIRCam broad-band imaging and NIRSpec integral-field spectroscopy. In particular, we extracted both the stellar and gaseous kinematics, thanks to the high quality proprietary data. Our main results can be summarised as follows:

\begin{enumerate}

\item Both galaxies host prominent stellar bars with lengths of $R_{\rm bar}\sim6$ kpc and bar-to-disc size ratios of $R_{\rm bar}/h\sim2.1$. These values place the two systems toward the upper end of the bar-length distribution at $z\sim1$--$1.5$ and are comparable to those measured in massive barred galaxies in the local Universe.

\item The structural properties of these galaxies indicate that their bars are already dynamically evolved at $z\sim1$. Their large bar-to-disc size ratios ($R_{\rm bar}/h\sim2.1$) and substantial bar strengths ($S_{\rm bar}\sim0.5$) suggest that the bars are unlikely to be recently formed or transient features, but rather long-lived structures that have already undergone significant secular evolution.

\item The two galaxies exhibit stellar and gaseous discs dominated by outer rotation ($v_{\rm g,rot}/\sigma_{\rm g}>1$) together with an inner gas component with large velocity dispersions, typical of dynamically warm discs at high redshift. The coexistence of such conditions with a strong bar provides direct observational evidence that bar formation and survival are not restricted to dynamically cold discs. However, their kinematic maps reveal some differences: EGS-12823 displays relatively regular large-scale rotation, whereas EGS-24154 exhibits a more complex distribution of the stellar and gas velocity dispersions. These results demonstrate that bars can evolve in discs with substantially different internal dynamical states.

\item The peculiar kinematic signatures observed in the central regions are consistent with bar-driven gas flows and non-circular stellar motions. These features suggest that secular processes associated with the bars are already actively shaping the internal evolution of these galaxies by $z\sim1.2$.

\item The large bar lengths relative to the host disc scale lengths suggest that these systems may already have developed bars comparable in extent to those observed in local galaxies. This supports two different scenarios. In one scenario, bar growth occurs predominantly at early cosmic times, while subsequent evolution is driven mainly by the continued growth of the host disc, leading to a gradual decline in the $R_{\mathrm{bar}}/h$ ratio over cosmic time. In contrast, it could be also posible that the growth of bar and disc happend at the same time keeping the ration $R_{bar}/h$ constant during the bar lifetime.

\item The origin of these bars is likely linked to a combination of internal disc instabilities and external perturbations. The presence of nearby companions suggests that tidal interactions may have contributed to triggering or accelerating bar growth, although secular evolution driven by internal processes could account as well for the observed bar properties.

\end{enumerate}

Overall, our results indicate that a fraction of massive disc galaxies at $z \sim 1$ have already reached a dynamically mature state, hosting well-developed bars and undergoing bar-driven secular evolution. This suggests that the onset of secular processes in galaxy evolution may occur significantly earlier than previously assumed.

\begin{acknowledgements}
We thank H.~\"Ubler for his help in the calibration of the data and valuable feedback. This work is based on observations made with the
NASA/ESA/CSA JWST and associated with program JWST-GO-5766. The data were obtained from the Mikulski Archive for Space Telescopes, which is operated by AURA, Inc., under NASA contract NAS 5-03127. 
JALA acknowledges financial support from grant PID2023-153342NBI00, funded by the Agencia Estatal de Investigación of the Ministerio de Ciencia, Innovación y Universidades (MICIU/AEI/10.13039/501100011033) and European Regional Development Fund (ERDF). 
VC is supported by ANID through the FONDECYT grant no. 11250723. 
LM, DG and AN are supported by ANID through the FONDECYT REGULAR grant no. 1260699. AN acknowledges financial support from ANID Doctorado Nacional 2024 project number 21241535.
LC acknowledges funding support from grants PID2025-169195NB-I00 and PID2025-174546NB-I00 awarded by MICIU/AEI/10.13039/501100011033 and ERDF and from "la Caixa" Foundation fellowship LCF/BQ/PR24/12050015.
EMC and AP acknowledge the support by the Padua University grants DOR 2024-2026.
AdLC is supported by grants RYC2022-035838-I. AdLC and JMA acknowledge financial support from the Spanish Ministry of Science, Innovation, and Universities (MICIU) through PID2025-174546NB-I00 (TRAMWAYS project).
MP acknowledges support from grants PID2021-127718NB-I00, PID2024-159902NA-I00, and RYC2023-044853-I funded by MICIU/AEI/10.13039/501100011033 and El Fondo Social Europeo Plus (FSE+).
TK acknowledges support from the Basic Science Research Program through the National Research Foundation of Korea (NRF) funded by the Ministry of Education (No.~RS-2025-25399934).
YHL acknowledges support from the National Research Foundation of Korea (NRF) funded by the Korean government (MSIT; No.~RS-2026-25482692) and by the Ministry of Education (No.~RS-2023-00249435). 
The work of M.R. and A.H. is supported by the Ferdowsi University of Mashhad.
\end{acknowledgements}

\bibliography{bibliografia}

\end{document}